\documentclass[11pt,a4paper]{article}
\usepackage[a4paper,hmargin=19.3mm,vmargin=25mm]{geometry}
\usepackage[T1]{fontenc}
\usepackage{newtxtext,newtxmath}
\usepackage{amsmath}
\usepackage{graphicx}
\usepackage{booktabs,array}
\usepackage{xcolor}
\usepackage[font=small,labelsep=period]{caption}
\usepackage[numbers,sort&compress]{natbib}
\usepackage{authblk}
\usepackage[colorlinks=true,linkcolor=black,citecolor=black,urlcolor=blue!60!black,breaklinks=true]{hyperref}
\usepackage{xurl}
\hypersetup{pdftitle={Progress in Laue photonic crystals: towards a joint nomenclature and crystalline hosts},
  pdfauthor={Edvinas Aleksandravicius, Gabrielius Kontenis, Indre Meskelaite, Domas Paipulas, Sima Rekstyte Paipuliene, Rimantas Budriunas, Vygantas Mizeikis, Saulius Juodkazis, Kestutis Staliunas, Darius Gailevicius}}

\newcommand{\mailat}{\kern0.04em\raisebox{-0.06ex}{\fontsize{8.2}{8.2}\selectfont\makebox[1.1em][c]{\textbigcircle}%
  \kern-1.1em\makebox[1.1em][c]{\raisebox{0.20ex}{\fontsize{7.2}{7.2}\selectfont a}}}\kern0.04em}
\newcommand{\maildot}{\raisebox{-0.45ex}{\textperiodcentered}}

\title{Progress in Laue photonic crystals: towards a joint nomenclature and crystalline hosts}
\author[1]{Edvinas Aleksandravi\v{c}ius}
\author[1]{Gabrielius Kontenis}
\author[1]{Indr\.{e} Me\v{s}k\.{e}lait\.{e}}
\author[1]{Domas Paipulas}
\author[1]{Sima Rek\v{s}tyt\.{e} Paipulien\.{e}}
\author[1]{Rimantas Budriunas}
\author[2]{Vygantas Mizeikis}
\author[3]{Saulius Juodkazis}
\author[4,5]{Kestutis Staliunas}
\author[1,*]{Darius Gailevi\v{c}ius}
\affil[1]{Laser Research Center, Faculty of Physics, Vilnius University, Saul\.{e}tekio al.~10, LT-10223 Vilnius, Lithuania}
\affil[2]{Research Institute of Electronics, Graduate School of Engineering, Shizuoka University, 3-5-1 Johoku, Chuo-ku, Hamamatsu 432-8011, Japan}
\affil[3]{Optical Sciences Centre, Swinburne University of Technology, Hawthorn, Victoria 3122, Australia}
\affil[4]{Departament de F\'{\i}sica i Enginyeria Nuclear, Universitat Polit\`ecnica de Catalunya (UPC), Colom 11, E-08222 Terrassa, Barcelona, Spain}
\affil[5]{Instituci\'o Catalana de Recerca i Estudis Avan\c{c}ats (ICREA), Passeig Lluis Companys 23, E-08010 Barcelona, Spain}
\affil[*]{Corresponding author: {\normalfont\small darius\maildot gailevicius\mailat ff\maildot vu\maildot lt}}
\date{\small Preprint of a manuscript for the Proceedings of SPIE (SPIE Photonics West 2027, paper 14448-22)}

\begin{document}
\maketitle

\begin{abstract}
Laue photonic crystals are a special type of photonic device platform. The name Laue refers to the operating mode of deflection in quasi-stop bands rather than reflection from the photonic (partial) stop bands. They were first conceptualized as spatial filters — low-pass angular filters — and later developed into dispersion-engineered devices via chirp tailoring. The problem is that they were experimentally demonstrated in materials that are easy to process and prototype via femtosecond direct laser writing. The first examples were written in fused silica and later in various other glasses. However, the greatest benefit of such Laue photonic crystal devices lies in high-intensity laser applications. The paradox is that high-bandgap or high-nonlinearity materials are of interest in such domains. It happens that such materials are crystalline and therefore anisotropic, or exhibit large bandgaps, brittleness or high refractive indices. This poses fabrication challenges. We demonstrate here two approaches, as either shorter wavelengths, reaching into the UV domain, or shorter pulse durations, moving into the sub-100 fs domain, are the key enabling changes. In addition, a longstanding problem emerged. As fabrication approaches progressed, so did analytical and numerical techniques. In particular, the increasing refractive index contrast and achievable length of the structures required moving from approximate analytical methods to those capable of more accurately describing the device's operation at large propagation lengths and high diffraction efficiencies. We characterized the structures by an “s” parameter that made sense in a three-harmonic scattering matrix approach and, moving to each improved iteration, retained the term, however, applying it in a different context as we refined our beam-propagation numerical approaches. We have reached a point where we retrospectively need to establish a universal definition and a common basis for comparison to be able to measure the progress made in both fabrication and optical performance. In the current manuscript, we address both the leap to crystalline hosts and the standardization of terms.

\end{abstract}

\section{Introduction}
\label{sec:intro}

A spatial filter must redirect selected angular components within the available crystal length. A grating in a frequency converter must also leave the crystal able to generate light at the new frequency. Both requirements extend beyond writing a track with a large refractive-index change: the tracks must act together across the aperture, and the surrounding crystal must retain its optical function.

Sapphire offers hardness, thermal conductivity and laser-damage resistance, and $\beta$-BaB$_2$O$_4$ ($\beta$-BBO) a birefringent medium for frequency conversion~\cite{Chen2014Review,Nikogosyan1991}. In both hosts, stress around the written tracks favors cracks~\cite{Juodkazis2006PRL,Juodkazis2007,Eimerl1987}, structures of large volume accumulate it, and in sapphire written with near-infrared pulses they fracture~\cite{Aleksandravicius2027OLT}. Measurements in transmission are valuable because sectioning through the tracks can release the stress or fracture the sample.

We revisit two experiments that address different parts of this problem~\cite{Aleksandravicius2027OLT,Aleksandravicius2026arXivBBO}. In sapphire, the question is how much angular filtering is obtained per unit length; in $\beta$-BBO, how much second-harmonic light emerges and into which orders. The experiments were reported previously. Section~\ref{sec:geometry} compares the writing geometries and the applications, and Sec.~\ref{sec:characterization} the optical read-outs. New here are the comparison of the sapphire and glass filters with one definition of the coupling and five models of a written layer (Sec.~\ref{sec:sparam}), and the re-estimate of the writing fluences of the compared works with one focusing model (Sec.~\ref{sec:fluence}).

\section{Writing geometries and applications}
\label{sec:geometry}

\begin{figure}[t]
\centering
\includegraphics[width=\textwidth]{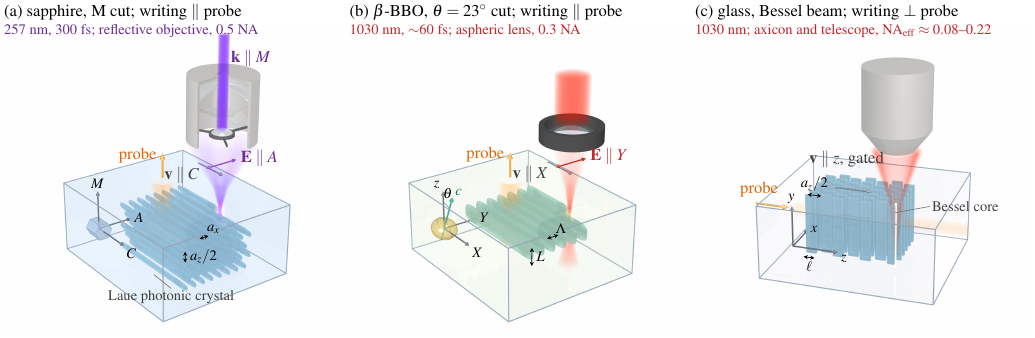}
\caption{Writing geometries (schematic, not to scale), with the writing beam parallel (a, b) or perpendicular (c) to the probe (orange). (a) Deep-UV writing of a Laue photonic crystal in M-cut sapphire with a reflective objective, whose central obscuration makes the beam an annular cone. Layers of lines along $C$ (period $a_x$ along $A$) are stacked along $M$ every $a_z/2$, every second layer shifted by $a_x/2$. (b) Single-layer volume grating (period $\Lambda$, length $L$ along $z$) in $\beta$-BBO; the optic axis $c$ lies in the $X$--$z$ plane, and the index ellipsoid is drawn with exaggerated birefringence. (c) Bessel-beam writing of a Laue photonic crystal in glass~\cite{Gailevicius2019OL,Gawali2020,Aleksandravicius2025OE}: each line is a slab along the Bessel core, its length $\ell$ along the probe is set by gating the beam during the scan, and $a_x$ runs along the line of sight. $\mathbf{k}$, $\mathbf{E}$, $\mathbf{v}$: propagation direction, polarization and scan velocity of the writing beam.}
\label{fig:geometry}
\end{figure}

\begin{table}[t]
\caption{Writing and read-out parameters of the two crystal types~\cite{Aleksandravicius2027OLT,Aleksandravicius2026arXivBBO}.}
\label{tab:params}
\centering
\footnotesize
\begin{tabular}{@{}>{\raggedright\arraybackslash}p{3.0cm}>{\raggedright\arraybackslash}p{6.3cm}>{\raggedright\arraybackslash}p{6.9cm}@{}}
\toprule
 & Sapphire, Laue photonic crystals & $\beta$-BBO, volume gratings \\
\midrule
Laser & Pharos (Light Conversion), fourth harmonic & Carbide (Light Conversion), MIKS1\_S multipass cell ($n_2$-Photonics) \\
Wavelength; pulse duration & 257~nm; 300~fs & 1030~nm; ${\sim}60$ and ${\sim}240$~fs \\
Repetition rate & 100~kHz & 60~kHz \\
Photon energy; band gap & 4.82~eV; ${\approx}8.8$~eV (two photons suffice) & 1.20~eV; ${\approx}6.4$~eV (at least six photons) \\
Focusing & reflective objective LMM40X-UVV (Thorlabs), 0.5~NA & aspheric lens, 0.3~NA \\
Crystal cut; triad & M cut; $\mathbf{k}\parallel M$, $\mathbf{v}\parallel C$, $\mathbf{E}\parallel A$ & $\theta=23^\circ$, $\Phi=90^\circ$; $\mathbf{E}\parallel Y$ (ordinary), lines along $X$ or $Y$ \\
Scan speed & 0.2~mm/s & 1~mm/s \\
Exposure range & 26--408~J/cm$^2$ (peak fluence) & 0.05--2.01~$\mu$J (pulse energy) \\
Structure & $a_x=4\,\mu$m, $a_z=118.6\,\mu$m; series of $N=2$--9 layers (0.48~mm aperture; 134 and 267~J/cm$^2$); 8 layers with a 3~mm aperture (408~J/cm$^2$) & $\Lambda=4\,\mu$m, one layer, $200\times200\,\mu$m$^2$ \\
Depth & 250\,$\mu$m (top layer) to 724\,$\mu$m (ninth layer) & 200\,$\mu$m \\
Read-out & $T(\theta)$ at 633~nm; retardance at 635~nm & $\eta_{\pm1}$ at 632.8~nm; type-I SHG, 1030$\rightarrow$515~nm \\
\bottomrule
\end{tabular}
\end{table}

\subsection{Deep-UV writing in sapphire}
\label{sec:sapphire}

The sapphire structures were written with 257~nm, 300~fs pulses, focused by a reflective objective of 0.5~NA into M-cut sapphire, with the beam along $M$, the scan along $C$ and the polarization along $A$ (Fig.~\ref{fig:geometry}(a), Table~\ref{tab:params})~\cite{Aleksandravicius2027OLT}. Two photons of 4.82~eV exceed the band gap of about 8.8~eV~\cite{French1990}; at 1030~nm at least eight are needed. This difference of the excitation motivates UV writing, although the share of two-photon absorption in the permanent modification was not measured. Over the whole available range of nominal peak fluence, 26--408~J/cm$^2$, no fracture was observed, whereas the near-infrared structures, written with a refractive objective of 0.6~NA, fractured and scattered strongly. The two cases differ in the focusing optics as well as in the wavelength, which leaves the microscopic origin of the improvement open.

Lines spaced by $a_x$ form one layer, and every second layer is shifted by $a_x/2$, so that one longitudinal period $a_z$ contains two layers (Laue geometry). The period is set by the geometry factor $Q$,
\begin{equation}
a_z=\frac{2a_x^2n}{\lambda Q},
\label{eq:az}
\end{equation}
where $n$ is the refractive index of the host at the vacuum wavelength $\lambda$ of the light to be filtered; $2a_x^2n/\lambda$ is the self-imaging (Talbot) length of the transverse period. With $a_x=4\,\mu$m, $Q=0.75$ and $\lambda=633$~nm, $a_z=118.6\,\mu$m. The largest aperture, 3~mm, was written with eight layers at 408~J/cm$^2$. The coupling analysis of Sec.~\ref{sec:sparam} uses separate series with 0.48~mm apertures and two to nine layers at 134 and 267~J/cm$^2$.

\subsection{Short-pulse writing in \texorpdfstring{$\beta$}{beta}-BBO}
\label{sec:bbo}

In $\beta$-BBO, single-layer gratings of period $\Lambda=4\,\mu$m were written at 1030~nm with pulses of about 60 or 240~fs, set with a multipass-cell compressor, through an aspheric lens of 0.3~NA (Fig.~\ref{fig:geometry}(b))~\cite{Aleksandravicius2026arXivBBO,Meskelaite2026}. The writing beam was an ordinary wave ($\mathbf{E}\parallel Y$), which avoids its walk-off and an axially displaced second focus~\cite{Waidhas2025}. With 60~fs pulses and lines along $X$, the gratings showed no visible cracks up to the highest energy available, 2.01~$\mu$J; with 240~fs pulses they darkened and became irregular above 0.28~$\mu$J. Lines along $Y$ gave weaker gratings (at most 8.1\% in the first order) and cracked from 1.37~$\mu$J, so that the results below hold for lines along $X$. The writing beam propagates within about $1^\circ$ of type-I phase matching and generates its second harmonic during writing; three photons at 515~nm suffice to bridge the band gap of about 6.4~eV~\cite{French1991}, and the contribution of this channel was not measured. The gratings are written at 1030~nm, but the same question, how energy is deposited without exceeding the fracture limit of the host, links them to the deep-UV route: $\beta$-BBO is transparent at 257~nm, and deep-UV writing of nonlinear crystals remains to be tested.

\subsection{Writing perpendicular to the probe}
\label{sec:perp}

In the two geometries above, the axial length $\ell$ of a layer along the probe is the length of the modified zone along the writing beam. It is set by the focus and the nonlinear propagation of the writing pulse and is rarely measured. Laue photonic crystals (PhCs) in glass have also been written with a Bessel beam perpendicular to the probe (Fig.~\ref{fig:geometry}(c))~\cite{Gailevicius2019OL,Gawali2019,Gawali2020,Aleksandravicius2025OE}: the sample is scanned along the probe axis while the beam is gated, and $\ell$ follows from the gate, the width of the core (1.7--4.7\,$\mu$m) and the modification threshold. The layer length is then a writing parameter; where the gate is recorded, this removes the largest uncertainty of the index contrast obtained from the optical read-out (Sec.~\ref{sec:sparam}).

\subsection{Applications}
\label{sec:applications}

\begin{figure}[t]
\centering
\includegraphics[width=\textwidth]{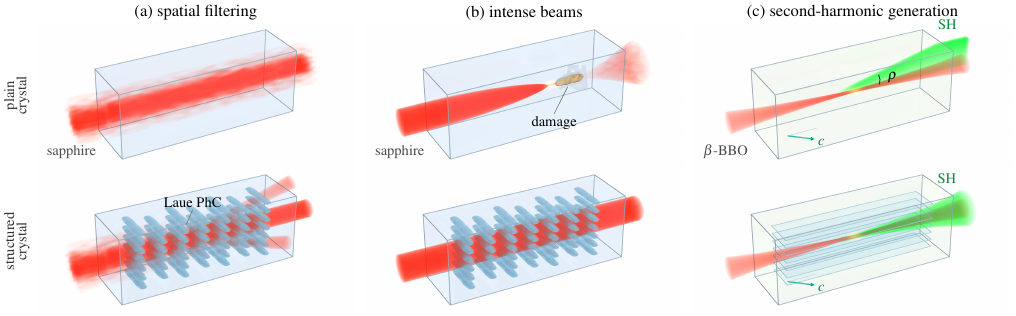}
\caption{Applications that require crack-free volume structures in crystals (schematic, not to scale; upper row: plain crystal, lower row: structured crystal). (a) A Laue PhC deflects the angular components at its resonant angles~\cite{Purlys2013,Gailevicius2019OL,Aleksandravicius2027OLT}. (b) An intense beam self-focuses and damages the crystal; a Laue PhC counteracts self-focusing, as demonstrated in glass~\cite{Aleksandravicius2024OLT,Aleksandravicius2025OE}. (c) In second-harmonic generation with a focused beam, the second harmonic (SH) leaves the fundamental at the walk-off angle $\rho$ (exaggerated); with a transverse index grating, the SH is predicted to propagate with the fundamental~\cite{Aleksandravicius2026PRA}.}
\label{fig:apps}
\end{figure}

The applications rely on the modification of the angular dispersion by a periodic index structure (Fig.~\ref{fig:apps}). A Laue PhC removes the angular components that are resonant with its lattice. Such filters have been written in glass~\cite{Maigyte2010,Purlys2013,Maigyte2015,Gailevicius2019OL}, designed for a prescribed angular transmission with aperiodic layer spacings~\cite{Gailevicius2017}, given axial symmetry to enhance the on-axis component~\cite{Gailevicius2021AnnPhys}, used inside laser resonators~\cite{Gailevicius2016,Gawali2019,Gawali2020} and written in sapphire~\cite{Aleksandravicius2027OLT} (Fig.~\ref{fig:apps}(a)). The longitudinal period need not be written. A single transversely periodic layer inside a resonator is traversed at every round trip, so that the unfolded cavity is a PhC with the round-trip length as its longitudinal period; such a cavity is quasi-self-imaging when this length is close to the Talbot length, $Q\approx1$ in Eq.~(\ref{eq:az}). A circular grating a few Talbot lengths in front of a mirror, equivalent to two gratings at twice that distance, enhanced the axial far-field intensity about six times~\cite{Lymarenko2021}; with a periodically structured pump of a membrane external-cavity laser, the divergence was stabilized at the transverse period that matches the resonator length, taken as the longitudinal period~\cite{Kontenis2024}.

A suitably modulated PhC counteracts the self-focusing of an intense beam~\cite{Aleksandravicius2024OLT,Aleksandravicius2025OE} (Fig.~\ref{fig:apps}(b)), and a nearly transverse index grating in a birefringent nonlinear crystal is predicted to remove the leading contribution of the spatial walk-off in second-harmonic generation while phase matching is recovered~\cite{Aleksandravicius2026PRA} (Fig.~\ref{fig:apps}(c)). These two functions have not been demonstrated in a crystal: they require index structures that are uniform over the aperture, of low loss over millimeter lengths and compatible with the quadratic susceptibility of the host.

\section{Optical read-out}
\label{sec:characterization}

\begin{figure}[t]
\centering
\includegraphics[width=\textwidth]{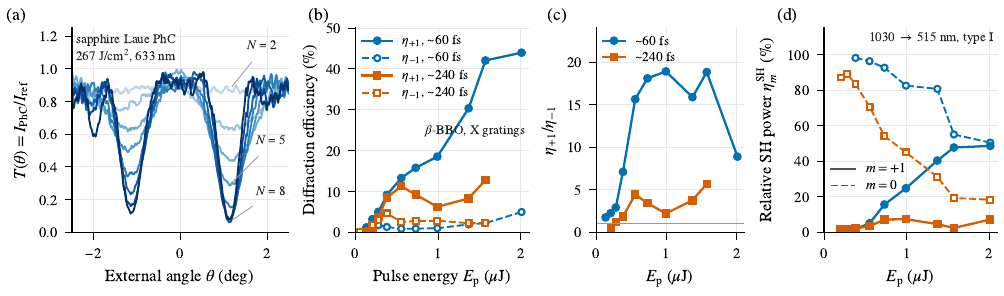}
\caption{Optical read-outs (original measurements, re-plotted). (a) Angular transmittance of sapphire Laue PhCs with $N=2$--9 layers written at 267~J/cm$^2$, ratio of the far-field profiles of a focused He--Ne probe transmitted through the PhC and through an unstructured region~\cite{Aleksandravicius2027OLT}; darker lines, larger $N$. (b) First-order efficiencies at normal incidence of the $\beta$-BBO gratings with lines along $X$ and (c) their ratio $\eta_{+1}/\eta_{-1}$~\cite{Aleksandravicius2026arXivBBO}; the 240~fs series has no measurement at 2.01~$\mu$J. (d) Second-harmonic power in the zeroth (dashed) and $+1$ (solid) orders relative to that of an unwritten region; colors as in (b), and the $-1$ order is not drawn.}
\label{fig:char}
\end{figure}

\subsection{Sapphire as an angular filter}

A focused 633~nm probe contains a range of incidence angles. Dividing its far-field profile by the profile transmitted through an unwritten region of the plate gives the angular transmittance $T(\theta)$, with two filtering lines near $\pm1.13^\circ$ in air (Fig.~\ref{fig:char}(a)). Because the first diffraction orders, at about $\pm9^\circ$, lie outside the probe spectrum, $T(\theta)$ is the transmittance of a plane wave incident at $\theta$. The minimum of $T$ within a line, the transmittance modulation $T_\mathrm{mod}(N)$ of Ref.~\cite{Aleksandravicius2027OLT}, is the observable of Sec.~\ref{sec:sparam}. Away from the lines, the stronger series transmits $0.91\pm0.02$ relative to the substrate. Light diffracted outside the collection angle contributes to this deficit (a lossless multi-order model gives 0.93), so that the deficit alone does not quantify absorption. Polarimetric retardance maps at 635~nm~\cite{Honda2018} of the crystal with the 3~mm aperture gave 0.47~waves inside the structure against 0.22~waves in the substrate, without fracture at its boundary; form birefringence and strain are not separated~\cite{Aleksandravicius2027OLT}.

The two filtering lines are not equally deep: with six layers written at 267~J/cm$^2$, the minima are 0.15 and 0.34 (Fig.~\ref{fig:char}(a)). The published $T_\mathrm{mod}(N)$ is that of the deeper line. Unequal lines are a known consequence of asymmetric voxels: in glass PhCs they depended on the polarization and the scan direction of the writing beam, were attributed to an effectively tilted index structure, and were described by two scattering coefficients, one for each line~\cite{Gailevicius2015LJP}. We give both values where the difference matters (Sec.~\ref{sec:sparam}) and do not analyze its origin further.

\subsection{Diffraction and frequency conversion in the same crystal}

The efficiency of order $m$, $\eta_m=P_m/P_\mathrm{in}$, was measured at normal incidence with a weakly focused He--Ne probe~\cite{Aleksandravicius2026arXivBBO}. For lines along $X$ at a common writing energy of 1.57~$\mu$J, shortening the pulses raised $\eta_{+1}$ from 12.8\% to 42.1\%, and the 60~fs series reached 44.0\% at 2.01~$\mu$J (Fig.~\ref{fig:char}(b)), above the 33.9\% that a thin sinusoidal phase grating can give. The pulses of about 60~fs came from a single-stage multipass-cell compressor (MIKS1\_S, $n_2$-Photonics) behind the 1030~nm Yb:KGW laser, the enabling technology of this result: the two pulse durations were set by the chirp of the amplifier output before the cell, with the focusing optics and the alignment behind it unchanged~\cite{Aleksandravicius2026arXivBBO}. The first orders are unequal, with $\eta_{+1}/\eta_{-1}$ up to 19 (Fig.~\ref{fig:char}(c)). An unslanted symmetric grating diffracts equally into both orders at normal incidence; the imbalance is consistent with a tilt between the probe and the grating planes or with a laterally asymmetric modulation, the single-layer counterpart of the unequal filtering lines above. Within a coupled-wave model of a slanted grating, the efficiencies correspond to zones of the length $L=30$--45\,$\mu$m~\cite{Aleksandravicius2026arXivBBO}, for which the Klein--Cook parameter~\cite{KleinCook1967} is 4.5--6.7, between the thin and the thick regimes. The data constrain a combination of tilt, length, profile and index amplitude, not each of them.

A separate measurement used type-I phase matching to generate 515~nm light from a 1030~nm beam of about 55\,$\mu$m diameter. At the highest writing energy of the 60~fs series, the orders 0, $+1$ and $-1$ carried 50.5\%, 48.6\% and 4.9\% of the SH power generated in an unwritten region (10.9~mW), 104\% together (Fig.~\ref{fig:char}(d)); the central beam alone would miss about half of the collected signal. For the 240~fs gratings, the three orders together carried 26\%. Sums near or above 100\% can arise from the normalization or from changed conditions of generation and do not show an enhanced conversion. The SH may be generated mainly in the unmodified material and redistributed by the grating, so that the quadratic susceptibility inside the written lines is not determined.

\section{From one layer to a whole filter}
\label{sec:sparam}

\subsection{Phase of a layer and coupling per unit length}

The strength of one written layer is expressed by the scattering parameter $s$, the peak-to-valley optical phase of the equivalent sinusoidal layer at the probe wavelength~\cite{Aleksandravicius2027OLT},
\begin{equation}
s=\frac{2\pi}{\lambda}\,\Delta n_\mathrm{pv}\,\ell_\mathrm{eff},
\label{eq:s}
\end{equation}
where $\Delta n_\mathrm{pv}$ is the sinusoidal-equivalent peak-to-valley index contrast, twice the amplitude of the first transverse Fourier harmonic of the index change, and $\ell_\mathrm{eff}$ the effective axial length of the layer. A thin layer acts as the phase screen $\exp[\mathrm{i}(s/2)\cos(2\pi x/a_x)]$, which transfers the amplitude $\mathrm{i}J_1(s/2)\simeq\mathrm{i}s/4$ into a first order ($J_1$, Bessel function of the first kind); the power in that order is about $s^2/16$. Successive layers add coherently at the resonance, $k_z(k_x)-k_z(k_x+q)=2\pi/a_z$ with $q=2\pi/a_x$, where the propagation over $a_z/2$ compensates the alternating transverse shift. In the two-wave limit, the transmittance of the resonant component after $N$ layers is
\begin{equation}
T(N)=\cos^2\!\left[N J_1(s/2)\right]\simeq\cos^2(Ns/4),\qquad N_\pi=\frac{\pi}{2J_1(s/2)}\approx\frac{2\pi}{s},
\label{eq:pendel}
\end{equation}
where $N_\pi$ is the number of layers to the first extinction. The first form is the Bessel-function model of Ref.~\cite{Aleksandravicius2027OLT}; the second follows when the two resonant orders are retained in the phase generator. The rotation of $s/4$ per layer of spacing $a_z/2$ defines the effective coupling per unit length,
\begin{equation}
\kappa=\frac{s}{2a_z},
\label{eq:kappa}
\end{equation}
formed with the thin-screen value of $s$.

\subsection{Models compared}
\label{sec:models}

\begin{figure}[t]
\centering
\includegraphics[width=0.93\textwidth]{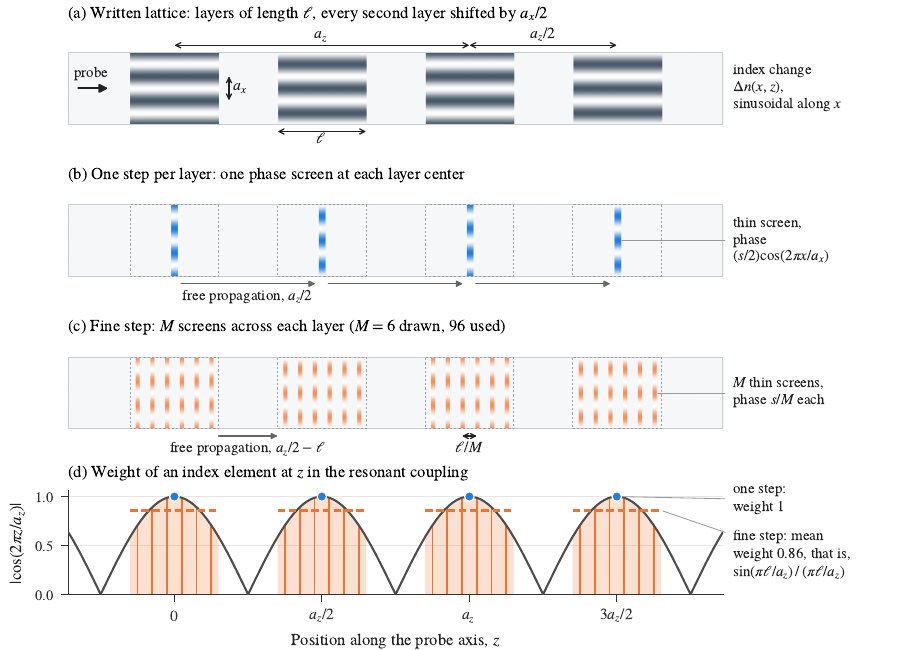}
\caption{Discretization of the lattice in the BPM (schematic, not to scale). (a) Index change of four layers of a Laue PhC: layers of the axial length $\ell$ at the spacing $a_z/2$, every second layer shifted by $a_x/2$. (b) One step per layer: each layer is one thin phase screen of the full phase $s$ at its center. (c) Fine step: each layer is divided into $M$ slices, each a thin screen of the phase $s/M$; six slices are drawn, 96 are used. (d) Weight with which an index element at the position $z$ contributes to the coupling of the resonant waves, $|\cos(2\pi z/a_z)|$. The one-step model places the whole layer at the weight 1 (dots); a uniform layer has the mean weight $\sin(\pi\ell/a_z)/(\pi\ell/a_z)$ (dashed lines), the reciprocal of the factor of Eq.~(\ref{eq:sinc}).}
\label{fig:slices}
\end{figure}

\begin{figure}[t]
\centering
\includegraphics[width=\textwidth]{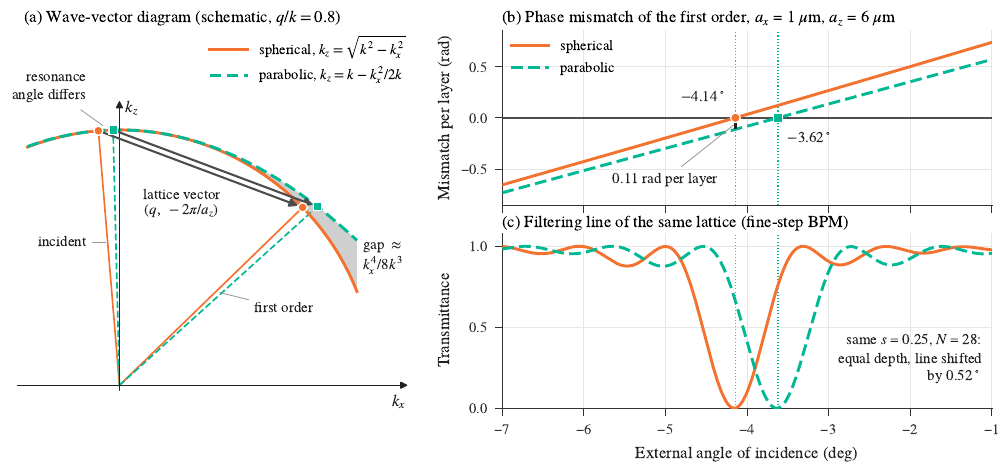}
\caption{Spherical and parabolic dispersion. (a) Wave-vector diagram (schematic). The lattice couples the incident wave to its first order when the lattice vector $(q,-2\pi/a_z)$ joins two points of the dispersion curve; at the first order, the parabola lies above the circle (shaded), so that the same lattice vector fits the two curves at different angles of incidence. (b) To scale, for the lattice of Ref.~\cite{Purlys2013} ($a_x=1\,\mu$m, $a_z=6\,\mu$m): phase mismatch between the incident wave and the first order accumulated per layer versus the external angle of incidence; the zero crossing is the resonance angle. (c) Transmittance of the zeroth order for 28 layers of this lattice with the same $s$ for both dispersion relations (fine-step BPM).}
\label{fig:dispersion}
\end{figure}

The earlier values of $s$, published with three definitions and counted per period or per layer, were converted to Eq.~(\ref{eq:s}) in Ref.~\cite{Aleksandravicius2027OLT} and re-estimated there from an observable: the fit of $T_\mathrm{mod}(N)$ (FIT), the number of layers $N_\mathrm{opt}$ of the deepest filtering (NOPT), or the band transmission of a chirped crystal (BAND). For Refs.~\cite{Maigyte2010} and~\cite{Gailevicius2015LJP}, we use the depth of a filtering line in the measured spectra after a known number of layers (LINE). Here these observables are inverted with the Bessel-function model and with four variants of the beam propagation method (BPM)~\cite{Poon2006,Aleksandravicius2024OLT}: one phase screen per layer (B1), or a fine step that resolves a layer of uniform index change over the length $\ell$ in 96 slices (BM), each with spherical, $k_z=\sqrt{k^2-k_x^2}$, or parabolic, $k_z=k-k_x^2/(2k)$, dispersion (Figs.~\ref{fig:slices} and~\ref{fig:dispersion}). The BPM is scalar and lossless. It is evaluated in the plane-wave basis of the lattice with 9 or 13 orders and a symmetric split step, and $T_\mathrm{mod}$ is the minimum over the angle within the filtering line, each model at its own resonance angle. The fine-step BPM agrees with the matrix exponential of the scalar coupled-wave operator within $10^{-5}$ in transmittance; this establishes numerical consistency, not validity for a given crystal.

Table~\ref{tab:inputs} lists the inputs of the inversions. For NOPT, $s$ is the smallest value for which $T_\mathrm{mod}$ after the given number of layers is at its minimum; for LINE, the smallest $s$ for which it equals the transmittance at the bottom of the line divided by that beside the line (the periods given in the works enter $\kappa$ and the fine-step value of $s$ only); for FIT, the smallest $s$ that minimizes the unweighted sum of the squared differences from the measured $T_\mathrm{mod}(N)$; for BAND, the smallest $s$ at which the mean transmittance of the chirped crystal over the listed angles falls to the reported value. A chirp that is linear in $Q$ instead of $a_z$ raises the BAND values by 5\%.

\begin{table}[t]
\caption{Inputs of the inversions of Table~\ref{tab:sparam}. $\lambda_\mathrm{p}$: probe wavelength; $n$: index of the host at $\lambda_\mathrm{p}$; $a_x$, $a_z$: transverse and longitudinal periods; observable with its bracket in parentheses; $\ell$: assumed axial length of a layer with its range or scenarios, and its source.}
\label{tab:inputs}
\centering
\footnotesize
\setlength{\tabcolsep}{3pt}
\begin{tabular}{@{}>{\raggedright\arraybackslash}p{3.1cm}rlr>{\raggedright\arraybackslash}p{2.5cm}>{\raggedright\arraybackslash}p{3.4cm}>{\raggedright\arraybackslash}p{4.3cm}@{}}
\toprule
Work & $\lambda_\mathrm{p}$ & $n$ & $a_x$ & $a_z$ & Observable (bracket) & $\ell$ ($\mu$m); source \\
 & (nm) & & ($\mu$m) & ($\mu$m) & & \\
\midrule
\csname @@input\endcsname s_inputs_table_v4.tex
\bottomrule
\end{tabular}
\end{table}

\subsection{Results}

\begin{figure}[t]
\centering
\includegraphics[width=\textwidth]{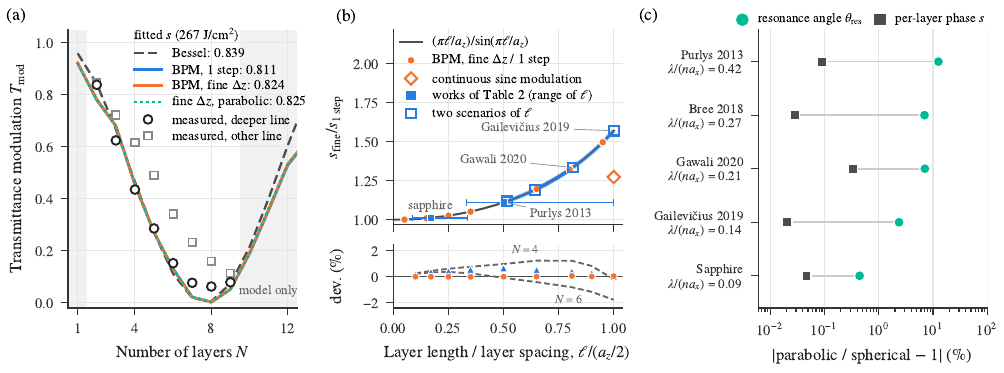}
\caption{Estimation of $s$. (a) Measured $T_\mathrm{mod}(N)$ of the sapphire PhCs written at 267~J/cm$^2$, deeper filtering line (circles), and four of the five models, each at its least-squares $s$ (key); the depth of the other line is shown for comparison (squares), and the shaded layer numbers were not measured. (b) Upper panel: ratio of $s$ from the fine-step BPM to $s$ from the one-step BPM versus the layer length relative to the layer spacing: BPM (dots), Eq.~(\ref{eq:sinc}) (line), continuous sinusoidal longitudinal modulation (diamond), and four works of Table~\ref{tab:inputs} at their $\ell$. Lower panel: deviation of the BPM ratio from Eq.~(\ref{eq:sinc}). (c) Relative difference between parabolic and spherical dispersion in the external resonance angle and in $s$ (fine-step BPM).}
\label{fig:sparam}
\end{figure}

\begin{table}[t]
\caption{Per-layer scattering parameter $s$ of Laue PhCs, Eq.~(\ref{eq:s}), re-estimated from the same observable with the Bessel-function model ($s_\mathrm{A}$), the one-step BPM ($s_\mathrm{B1}$) and the fine-step BPM ($s_\mathrm{BM}$, with its sensitivity range in parentheses: bracket of the observable and, for $^\ast$, range of $\ell$, varied one at a time); $s$ in units of $10^{-3}$, at the probe wavelength $\lambda_\mathrm{p}$. Basis: NOPT, number of layers of the deepest filtering; FIT, least-squares fit of $T_\mathrm{mod}(N)$; BAND, band transmission of a chirped crystal; LINE, depth of a measured filtering line after a known number of layers (see text). $\kappa=s_\mathrm{B1}/(2a_z)$. $\ell$: assumed axial length of a layer ($^\ast$estimated; $^\dagger$not documented for the measured crystal, two scenarios). $\delta$: deviation of $s_\mathrm{A}$, of $s_\mathrm{B1}$ and of the fine-step BPM with parabolic dispersion from $s_\mathrm{BM}$. $\Delta n_\mathrm{pv}=s_\mathrm{BM}\lambda_\mathrm{p}/(2\pi\ell)$. $^\ddagger$Deeper of the two filtering lines; the other line gives $s_\mathrm{B1}=616$ and 486 ($\kappa=2.60$ and 2.05~mm$^{-1}$). The last row is a numerical design.}
\label{tab:sparam}
\centering
\footnotesize
\setlength{\tabcolsep}{2.2pt}
\begin{tabular}{@{}llrlrrrrrlrrrr@{}}
\toprule
Work & Host & $\lambda_\mathrm{p}$ & Basis & $s_\mathrm{A}$ & $s_\mathrm{B1}$ & $\kappa$ & $\ell$ & $\dfrac{\ell}{a_z/2}$ & $s_\mathrm{BM}$ (range) & $\delta_\mathrm{A}$ & $\delta_\mathrm{B1}$ & $\delta_\mathrm{par}$ & $\Delta n_\mathrm{pv}$ \\
 & & (nm) & & \multicolumn{2}{c}{($10^{-3}$)} & (mm$^{-1}$) & ($\mu$m) & & ($10^{-3}$) & (\%) & (\%) & (\%) & ($10^{-3}$) \\
\midrule
\csname @@input\endcsname s_table2_body_v7.tex
\bottomrule
\end{tabular}
\end{table}

\emph{Phase per layer and coupling per unit length.} In the thin-screen values, the sapphire series written at 267~J/cm$^2$ is the strongest per layer: $s_\mathrm{B1}=0.81$ for the deeper line and 0.62 for the other, against 0.39 and 0.22 for the glass filters of Refs.~\cite{Gailevicius2019OL} and~\cite{Purlys2013} (Table~\ref{tab:sparam}). Its layers are 4.4 and 20 times farther apart, and per unit length it couples less: $\kappa=3.4$ and 2.6~mm$^{-1}$ for the two lines, against 7.35 and 18.7~mm$^{-1}$. The soda-lime crystals of Ref.~\cite{Gailevicius2015LJP}, with $s_\mathrm{B1}=0.14$ for their deepest line, have a coupling between these two, about 11~mm$^{-1}$. The fused-silica crystal of Ref.~\cite{Maigyte2010}, the first experimental filter of this kind, has the smallest phase per layer of the table, $s_\mathrm{B1}=0.084$ for the deeper of its two lines and 0.062 for the other; with layers 5.3\,$\mu$m apart, it couples as weakly as sapphire, $\kappa=4.0$ and 2.9~mm$^{-1}$. The model of that work was matched to the measurement with a product of coupling and length of 0.8, that is, 3.0~mm$^{-1}$, the value of the shallower line. The first minimum is estimated near $N_\pi=8$ layers in sapphire (10 for the other line), 16 in N-BK7, 28 or 46 in soda-lime glass and 74 in fused silica, that is, after 0.47, 0.21, 0.08 or 0.14, and 0.39~mm. This ranking describes the fabricated geometries and exposures, not the response of the hosts.

\emph{Analytical model.} The Bessel-function model and the one-step BPM agree within 0.3\% for the glass crystals and within 3.4\% for the sapphire series (Fig.~\ref{fig:sparam}(a)). Two thirds of the latter is the cubic term of $J_1$, $s^2/32=2.1\%$: the form $\cos^2(Ns/4)$ gives $s=0.820$ against 0.839, and the multi-order BPM 0.816 at the resonance and 0.811 at the minimum over the angle. The cubic term is thus not a correction toward the multi-order result.

\emph{Layer length.} The largest modeled correction is the axial length of the layer. Resolving a layer of uniform index change over the length $\ell$ raises the inferred $s$ by
\begin{equation}
\frac{s_\mathrm{BM}}{s_\mathrm{B1}}\approx\frac{\pi\ell/a_z}{\sin(\pi\ell/a_z)},\qquad \ell\leq\frac{a_z}{2},
\label{eq:sinc}
\end{equation}
because an index element at the distance $z'$ from the center of a layer contributes to the resonant coupling with the weight $\cos(2\pi z'/a_z)$ (Fig.~\ref{fig:slices}(d)); the BPM follows Eq.~(\ref{eq:sinc}) within 0.7\% for the observable $N_\mathrm{opt}$ (Fig.~\ref{fig:sparam}(b)). The thin-screen values are 10--13\% below the resolved ones for the glass crystals written with a Gaussian focus, 11--36\% below for the Bessel-written ones in the two scenarios of the gate, and less than 2\% below for sapphire at an assumed $\ell=10\,\mu$m. The index contrast is far less constrained than the phase: for $\ell=5$, 10 and 20\,$\mu$m, the stronger sapphire series gives $\Delta n_\mathrm{pv}=16$, 8.3 and $4.3\times10^{-3}$.

\emph{Dispersion.} Parabolic and spherical dispersion give the same $s$ within 0.4\% with the fine step and within 1.8\% with one step, but different filtering angles: $-4.14^\circ$ (spherical) against $-3.62^\circ$ (parabolic) for the lattice with $a_x=1\,\mu$m, whose first order propagates at $22^\circ$ in the glass (Figs.~\ref{fig:dispersion} and~\ref{fig:sparam}(c)). The line moves by two thirds of its width and keeps its depth. The paraxial approximation is adequate for $s$, but not for the design of $a_z$ for a target filtering angle at small $a_x$. Near $Q=1$ the angle is small and sensitive to both the model and the periods: for the lattice of Ref.~\cite{Maigyte2010} ($Q=0.98$), the two relations give $0.52^\circ$ and $0.28^\circ$, and the lines were observed at $1.3^\circ$, which a transverse period 3\% below the nominal one reproduces.

\emph{Vector coupling.} The scalar BPM, with either dispersion, sets the obliquity factor of the coupling to unity. In the leading order, the coupling of the incident wave (internal angle $\theta_0$) to the first order ($\theta_1$) differs from the scalar one by the factor $C_\mathrm{TE}=(\cos\theta_0\cos\theta_1)^{-1/2}$ for a probe polarized along the lines and by $C_\mathrm{TM}=C_\mathrm{TE}\cos(\theta_1-\theta_0)$ for a probe polarized in the plane of diffraction, and the inferred phase is $s_\mathrm{BM}/C$. For $a_x=1\,\mu$m, $C_\mathrm{TE}=1.038$ and $C_\mathrm{TM}=0.945$, a change of $-3.6\%$ or $+5.8\%$, more than that of the dispersion relation; for the lattice of Ref.~\cite{Gailevicius2019OL} it is $-0.9\%$ or $+0.1\%$, and for sapphire below 0.3\%. A coupled-wave calculation with these coupling coefficients reproduces the changes within 0.03 percentage points. The values of Table~\ref{tab:sparam} are scalar; the probe polarization of the earlier measurements is not on record.

\emph{Conventions and resolution.} The row of Ref.~\cite{Maigyte2010} (LINE) uses the far-field profile printed in that work for a crystal of 25 longitudinal periods, that is, 50 layers: its two filtering lines fall to 0.24 and 0.51 of the level beside them. The crystal has a square lattice of points in each layer and is evaluated for one pair of its four lines. The row of Ref.~\cite{Gailevicius2015LJP} (LINE) is fitted to the far-field spectra measured in that work behind crystals with $a_x=1.2\,\mu$m and 20 longitudinal periods, that is, 40 layers. The deepest of their six visible filtering lines falls to 0.04 of the level next to it, which gives $s_\mathrm{B1}=0.137$; the other five, at 0.34--0.71, give 0.06--0.10, and the two lines of one crystal are unequal there as well. The four deeper lines are 7--13~mrad wide, where the one-step BPM gives 12~mrad for 40 layers and 24~mrad for 20: $N$ of that work counts periods of two layers. Its coefficient, defined per period with $sN\approx1.5$ at complete filtering, is 0.48 of the $s$ of Eq.~(\ref{eq:s}); the deepest line corresponds to 0.066, close to the largest values reported there, about 0.06. For Ref.~\cite{Gailevicius2019OL}, the regular crystal probed at 633~nm is evaluated from its observed optimum of eight periods; the simulation of the chirped crystals of that work applies its parameter 0.14 as the cosine phase amplitude of one layer, that is, $s=0.28$~rad per layer at 970~nm in the convention of Eq.~(\ref{eq:s}). For the numerical design of Ref.~\cite{Bree2018}, defined with $s=0.138$, taking its 48 layers as $N_\mathrm{opt}$ gives 0.145 with the fine-step and 0.131 with the one-step BPM: the basis NOPT resolves $s$ within about 5\%. A single $s$ for all layers of the sapphire PhCs is an effective value, since the nominal fluence at the ninth layer is 0.43 of that at the top layer (Sec.~\ref{sec:fluence}).

\section{Writing fluence and excitation}
\label{sec:fluence}

\begin{table}[t]
\caption{Nominal single-pulse peak fluence $F$ and peak intensity $I=0.94F/\tau$ of the writing conditions (linear optics; Gaussian pulse of the duration $\tau$, full width at half maximum), re-estimated from the stated pulse energy $E$. Focusing: G, Gaussian beam focused by an objective or lens; B, Bessel beam (axicon and telescope). $\Delta x$: pulse spacing along the scan (--: not available here). Published: the exposure measure given in the work. $F$ in parentheses: with an oil--glass index mismatch of 0.007 at mid-depth (oil immersion), at a depth of 265\,$\mu$m, the length of the crystal (fused silica; the depth is not given, and the main value is without aberration), and at the ninth layer, 724\,$\mu$m (sapphire). Model factors: $K_\mathrm{p}$, pupil factor; $V$, vectorial correction; $S$, Strehl ratio of the interface aberration; $T_F$, Fresnel transmittance; $k_r$, radial wavenumber of the Bessel core; zone, length over which the on-axis fluence exceeds half of its maximum.}
\label{tab:fluence}
\centering
\scriptsize
\setlength{\tabcolsep}{2.4pt}
\begin{tabular}{@{}>{\raggedright\arraybackslash}p{2.3cm}>{\raggedright\arraybackslash}p{1.2cm}l>{\raggedright\arraybackslash}p{1.7cm}rr>{\raggedright\arraybackslash}p{2.25cm}rr>{\raggedright\arraybackslash}p{3.15cm}@{}}
\toprule
Work & Host & $\lambda$; $\tau$ & Focusing & $E$ & $\Delta x$ & Published & $F$ & $I$ & Model factors \\
 & & (nm; fs) & & ($\mu$J) & (nm) & & (J/cm$^2$) & (TW/cm$^2$) & \\
\midrule
\csname @@input\endcsname fluence_table_v7.tex
\bottomrule
\end{tabular}
\end{table}

The compared works give their writing conditions as pulse energy, peak intensity or peak fluence, each with its own definition of the focal spot. We re-estimated the single-pulse peak fluence of all of them, and of the $\beta$-BBO gratings, with one set of linear-optics models (Table~\ref{tab:fluence}). For a Gaussian beam focused by an objective or lens,
\begin{equation}
F=V\,S\,T_F\,K_\mathrm{p}\,\frac{\pi\mathrm{NA}^2E}{\lambda^2},\qquad K_\mathrm{p}=2\beta^2\tanh\frac{1-\varepsilon^2}{2\beta^2},
\label{eq:fluence}
\end{equation}
where $E$ is the pulse energy behind the focusing optics, $\beta$ the ratio of the $1/e^2$ beam radius to the pupil radius, $\varepsilon^2$ the obscured fraction of the pupil area (0.18 for the reflective objective), $T_F$ the Fresnel transmittance of the entrance face, $S$ the Strehl ratio of the aberration of the planar entrance face at the writing depth~\cite{Torok1995,Booth1998}, and $V$ the ratio of the vectorial to the scalar peak~\cite{RichardsWolf1959}. A filled pupil, $\beta=1$, was assumed where the filling is not given. For a Bessel beam formed by an axicon and demagnified $M$ times, with the radial wavenumber $k_r$ of the core and the $1/e^2$ radius $w$ of the Gaussian input beam, the largest on-axis fluence is~\cite{Durnin1987,McGloin2005}
\begin{equation}
F_\mathrm{max}=\frac{2\,\mathrm{e}^{-1/2}\,k_r\,T_F\,E\,M}{w},
\label{eq:bessel}
\end{equation}
and the fluence exceeds half of it over 0.26 and 1.4~mm in the two set-ups of Table~\ref{tab:fluence}.

Three observations follow. First, apart from Ref.~\cite{Purlys2013}, the published peak intensities are 0.3 to 2.4 times the re-estimated ones, because they were computed with different spot definitions; the value of Ref.~\cite{Purlys2013} is 25 times below the re-estimate, and the origin of this difference is left open. Second, the exposure differs in more than the fluence: the Bessel-written PhCs were written with 12--26~J/cm$^2$ per pulse, 1.4 to 12 times less than the Gaussian-written glass PhCs, and the pulse spacing ranges from 2~nm for the sapphire PhCs to 250~nm. Third, the values are nominal. For the sapphire PhCs, the ninth layer receives 0.43 of the fluence of the top layer ($S=0.17$ against 0.39) at equal pulse energy; for the dry lens of Ref.~\cite{Maigyte2010}, $S$ falls to 0.43 at a depth equal to the length of the crystal. Inside the host, the peak power exceeds the critical power of self-focusing~\cite{Marburger1975} about 15 times for the $\beta$-BBO gratings~\cite{Bache2013} and 6.5--13 times for the sapphire PhCs, if $n_2=3\times10^{-16}$~cm$^2$/W is assumed at 257~nm, so that the linear values bound the fluence at the focus in neither direction.

Two scales of the excitation can be set against these values. The first is the number of photons. A pulse of 0.82~$\mu$J brings $9.7\times10^{11}$ photons into the sapphire, and the Gaussian focus of this energy and of the nominal peak fluence, taken as its $1/e^2$ area times its confocal length (radius 0.42\,$\mu$m, length 8.0\,$\mu$m), holds $5.3\times10^{11}$ atoms: 1.8 photons per atom and pulse at the top layer and 0.34 at the ninth. In $\beta$-BBO this volume is about 50 times larger, and the pulses of 0.115--2.01~$\mu$J bring 0.04--0.6 photons per atom. An excited density of $10^{21}$~cm$^{-3}$ requires 0.017 photons per atom in sapphire (two per electron) and 0.082 in $\beta$-BBO (six per electron). This ratio is a scale, not a measure of the carrier density.

The second scale is the Keldysh parameter, $\gamma=\omega\sqrt{m^*E_g}/(eE_0)$, with the angular frequency $\omega$, the band gap $E_g$, the reduced effective mass $m^*$, the elementary charge $e$ and the field amplitude $E_0$ in the crystal; the excitation is of the multiphoton kind for $\gamma\gg1$~\cite{Keldysh1965}. With $m^*=0.5\,m_e$, $\gamma=1$ at 330~TW/cm$^2$ in sapphire at 257~nm and at 13~TW/cm$^2$ in $\beta$-BBO at 1030~nm. The nominal intensities of the sapphire PhCs exceed 330~TW/cm$^2$, but the nominal value does not identify the regime. With the two-photon absorption coefficient of sapphire measured at 264~nm, $\beta_2=9.4\times10^{-11}$~cm/W~\cite{Dragomir2002}, a Gaussian focus of the nominal peak intensity $I_0$ and the Rayleigh length $z_R$ is depleted before the focus, and the on-axis intensity at the peak of the pulse is
\begin{equation}
I(u)=\frac{I_0}{(1+u^2)\left[1+\beta_2I_0z_R\left(\arctan u+\pi/2\right)\right]},\qquad u=z/z_R.
\label{eq:tpa}
\end{equation}
For $z_R=4.0\,\mu$m, it stays below 19~TW/cm$^2$, for which $\gamma\approx4$, and the model transmits 8--13\% of the pulse energy. The estimate neglects the Kerr effect, the plasma and the obscured, aberrated pupil; the transmitted writing pulse was not measured. In $\beta$-BBO, the onsets of writing at the nominal 42 and 15~TW/cm$^2$ correspond to $\gamma=0.6$ and 0.9, and the second harmonic generated during writing adds a three-photon channel, so that the regime is not determined.

\section{Conclusions}
\label{sec:conclusions}

For a spatial filter, increasing the phase of a layer and reducing the distance between the layers are distinct design choices. We have demonstrated consistent PhCs fabricated in sapphire. The sapphire crystals have the largest phase per layer, and the more closely spaced soda-lime and N-BK7 crystals the larger coupling per unit length, 7.35--18.7 against 2.6--3.4~mm$^{-1}$ at 633~nm. The first long fused-silica PhC couples similarly, 2.9--4.0~mm$^{-1}$. With closer spacing, the phase accumulated across a finite layer matters more: a thin-screen estimate is 10--36\% low for the glass crystals and less than 2\% low for sapphire at an assumed layer length of 10\,$\mu$m. Among the model choices, the layer length outweighs the vector correction (up to 6\%), which outweighs the dispersion relation (1--2\% in the phase, but 13\% in the filtering angle at $a_x=1\,\mu$m and more near $Q=1$); the two filtering lines of one sapphire crystal differ by more than any of them, a consequence of voxel asymmetry that a comparison across works has to state. In a frequency converter, collecting several output orders distinguishes redistribution from an apparent loss of the central signal. Both examples favor assessing a written structure by the optical function required of the device: the measurements constrain that function more closely than the local index contrast or the nonlinear susceptibility. Writing perpendicular to the probe sets the layer length by the scan, and a quasi-self-imaging cavity sets the longitudinal period by the resonator. The nominal writing fluence is to be compared together with its focusing model and the pulse spacing, and it does not identify the excitation regime.

\appendix
\section{Data, scripts and use of AI tools}
\label{sec:data}

\subsection{Data and scripts}
Figures~\ref{fig:slices} and~\ref{fig:dispersion}(a) are schematic; Figs.~\ref{fig:dispersion}(b, c) and~\ref{fig:sparam} are computed with the models of Sec.~\ref{sec:sparam}. The measured data of Figs.~\ref{fig:char} and~\ref{fig:sparam}(a) are those of Refs.~\cite{Aleksandravicius2027OLT} and~\cite{Aleksandravicius2026arXivBBO}, re-plotted. The rows LINE of Table~\ref{tab:sparam} use the printed Fig.~4(a) of Ref.~\cite{Maigyte2010} and the measurement files behind Fig.~6 of Ref.~\cite{Gailevicius2015LJP}; for the latter, the printed figure gives the same line depths within 0.1.

\subsection{Use of AI tools}
\label{sec:ai}
Three AI models contributed to the analysis and to the presentation of the results: the language models Claude Opus 5.5 and Claude Fable 5.2 (Anthropic)~\cite{ClaudeOpus55,ClaudeFable52} and GPT-6.3 Astra (OpenAI) at medium reasoning effort~\cite{OpenAI_Astra_2026}, used through the coding agent Codex. The Claude models wrote the scripts that compute the models of Secs.~\ref{sec:sparam} and~\ref{sec:fluence}, draw Figs.~\ref{fig:slices}, \ref{fig:dispersion} and~\ref{fig:sparam}, re-plot the measured data and evaluate the measurement files of Ref.~\cite{Gailevicius2015LJP} and the printed profile of Ref.~\cite{Maigyte2010}, and the POV-Ray scenes of Figs.~\ref{fig:geometry} and~\ref{fig:apps}, and they drafted and revised the text. GPT-6.3 Astra assisted in analytical derivations, numerical calculations, the development of computational routines and language editing: it audited two drafts, re-ran the scripts, recomputed the models with independent code and proposed a shortened text, parts of which are used here. All measured data are original; none were generated or altered with these tools. No figure was made with an image-generation model.

\emph{Reproducibility without these tools.} The calculations can be repeated from the cited works, which contain the numerical method as code or pseudocode that needs only minor amendment. The supplement of Ref.~\cite{Aleksandravicius2027OLT} provides a Python script of 22 lines for the split-step model of a Laue PhC, which returns $T(\theta)$ and $T_\mathrm{mod}(N)$, and the expressions of the fluence model. Appendix~C of Ref.~\cite{Gailevicius2015LJP} and the supporting information of Ref.~\cite{Gailevicius2017} give the same method as a sequence of operators, including the division of a layer into slices, and Refs.~\cite{Poon2006} and~\cite{Aleksandravicius2024OLT} describe the split-step method in general, the former with MATLAB code. The amendments are the number of slices per layer, the dispersion relation, and a root search for the $s$ that reproduces the observable of Table~\ref{tab:inputs} by the rules of Sec.~\ref{sec:models}.

\section*{Acknowledgments}
K.S., D.G., and E.A.\ were supported by the ArtPM project from the Research Council of Lithuania, Grant Agreement No.\ S-MIP-24-10. I.M., D.P., S.P., and R.B.\ acknowledge the ``Universities' Excellence Initiative'' programme of the Ministry of Education, Science and Sports of the Republic of Lithuania (project No.\ S-A-UEI-23-6). K.S.\ was supported by the Spanish Ministry of Science, Innovation and Universities (MICINN), project PID2022-138321NB-C21. The authors thank $n_2$-Photonics GmbH for providing the MIKS1\_S multipass-cell compression module. The use of AI tools is described in Appendix~\ref{sec:ai}.

\bibliography{refs}
\bibliographystyle{unsrtnat}

\end{document}